\documentclass[a4paper, 10pt, twocolumn]{article}
\usepackage[british]{babel}
\usepackage{microtype}
\usepackage{amsmath,amsfonts,amsthm}
\usepackage[svgnames,table]{xcolor}
\definecolor{GammaDarkGreen}{rgb}{0.113,0.278,0.2745}
\definecolor{GammaCharcoal}{rgb}{0.0706, 0.0706, 0.0706}
\definecolor{GammaRed}{HTML}{B71325}
\definecolor{GammaGreen}{HTML}{004846}
\usepackage{booktabs}
\usepackage{lastpage}
\usepackage{graphicx}
\usepackage{enumitem}
\setlist{leftmargin=*,itemsep=0.4ex,parsep=0ex,topsep=0.8ex,partopsep=0ex}
\setlist[itemize]{label=\color{GammaRed}$\triangleright$}
\usepackage{sectsty}
\chapterfont{\normalfont\Large\color{GammaRed}}
\sectionfont{\normalfont\Large\color{GammaRed}}
\subsectionfont{\normalfont\large\color{GammaCharcoal}}
\subsubsectionfont{\normalfont\normalsize\color{GammaGreen}}

\usepackage{subfig}

\usepackage{caption}
\DeclareCaptionLabelFormat{abbrevfig}{\color{GammaRed}Fig.\ #2}
\DeclareCaptionLabelFormat{abbrevtab}{\color{GammaRed}Tab.\ #2}
\usepackage[pdftex]{hyperref}
\pdftrailerid{}
\hypersetup{colorlinks=true,linkcolor=GammaDarkGreen,citecolor=GammaDarkGreen,filecolor=GammaDarkGreen,urlcolor=GammaDarkGreen}

\addto\extrasenglish{%
}

\usepackage{geometry}
\usepackage[utf8]{inputenc}
\usepackage[T1]{fontenc}
\IfFileExists{nimbusmononarrow.sty}{\usepackage{nimbusmononarrow}}{}
\usepackage{tgheros}
\usepackage{sansmath}
\usepackage{fancyhdr}
\usepackage{titling}

\newcommand{\authorstyle}[1]{{\large\color{GammaCharcoal}#1}}
\newcommand{\institution}[1]{{\footnotesize\itshape\color{GammaDarkGreen}#1\/}}
\newcommand{\onbehalf}[1]{{\large\color{GammaCharcoal}#1}}

\pretitle{%
    \noindent
    \begin{minipage}[t]{0.63\textwidth}\vspace{20pt}
        \LARGE\color{GammaRed}
}

\posttitle{%
    \end{minipage}%
    \hfill
    \begin{minipage}[t]{0.33\textwidth}\vspace{-50pt}
        \raggedleft
        \includegraphics[width=\linewidth]{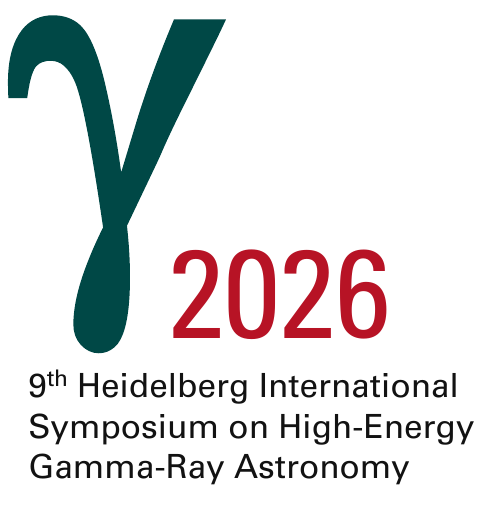}
    \end{minipage}%
}

\preauthor{\color{GammaDarkGreen}}
\postauthor{}
\predate{\begin{flushleft}\large\color{GammaRed}}
\postdate{\par\end{flushleft}}

\usepackage{lettrine}
\usepackage{xstring}
\newcommand{\initial}[1]{\lettrine[lines=2,findent=4pt,nindent=0pt]{\color{GammaRed}\emph{#1}}{}}
\newcommand{\lettrineabstract}[1]{\StrLeft{#1}{1}[\firstletter]\initial{\firstletter}\emph{{\StrGobbleLeft{#1}{1}}}}

\usepackage[backend=bibtex,style=numeric-comp,sorting=none,giveninits=true,citestyle=numeric]{biblatex}
\usepackage[autostyle=true]{csquotes}

\usepackage{amssymb}
\usepackage{tikz}
\usetikzlibrary{arrows.meta}
\definecolor{midgray}{HTML}{6B6B6B}
\definecolor{GammaTeal}{HTML}{18A295}

\newcommand{\etacar}{$\eta$~Carinae}
\newcommand{\gvel}{$\gamma^2$~Velorum}
\newcommand{\cu}{\%\ C.U.}

\title{
    Probing the periastron passage of WR\,140 at very high energies with\linebreak
    MAGIC and LST-1
}

\author{
	\authorstyle{Fr\'ias Garc\'ia-Lago,~F.\textcolor{GammaDarkGreen}{\textsuperscript{1}},
	L\'opez Oramas,~A.\textcolor{GammaDarkGreen}{\textsuperscript{1}}, Aguasca-Cabot,~A.\textcolor{GammaDarkGreen}{\textsuperscript{2}} and Carosi,~A.\textcolor{GammaDarkGreen}{\textsuperscript{3}} \onbehalf{for the MAGIC and CTAO-LST collaborations} with Martí-Devesa,~G.\textcolor{GammaDarkGreen}{\textsuperscript{4}} and De Becker,~M.\textcolor{GammaDarkGreen}{\textsuperscript{5}}}
	\newline\newline
    {\footnotesize
        \textsuperscript{\color{GammaDarkGreen}1}\institution{Instituto de Astrof\'isica de Canarias and Departamento de Astrofísica, Universidad de La Laguna, C. Vía Láctea, s/n, 38205, La Laguna, Santa Cruz de Tenerife, Spain.} \\
        \textsuperscript{\color{GammaDarkGreen}2}\institution{Institut de Fisica d’Altes Energies (IFAE), The Barcelona Institute of Science and Technology, Campus UAB, 08193, Bellaterra (Barcelona), Spain.}\\
        \textsuperscript{\color{GammaDarkGreen}3}\institution{National Institute for Astrophysics (INAF), I-00136 Rome, Italy.}\\
        \textsuperscript{\color{GammaDarkGreen}4}\institution{Institute of Space Sciences (ICE, CSIC), Carrer de Can Magrans, 08193 Cerdanyola del Vallès, Barcelona, Spain.} \\
        \textsuperscript{\color{GammaDarkGreen}5}\institution{Space sciences, Technologies and Astrophysics Research Unit - STAR, University of Liège, Quartier Agora, 19c, Allée du 6 Août, B5c, B-4000 Sart Tilman, Belgium.} 
        \\[1mm]
        \textnormal{Contact:} \href{mailto:fernando.frias@iac.es}{fernando.frias@iac.es}
    }\\
}
\date{}
\newcommand{\website}{\href{https://plan.events.mpg.de/event/543/}{Proceedings of the 9th Heidelberg Gamma-Ray Symposium}}

\begin{document}
\sansmath\maketitle
\thispagestyle{fancy}

\vspace{-3cm}

\lettrineabstract{Colliding-wind binaries (CWBs) are established particle accelerators, yet only \etacar{} has so far been firmly detected at very high energies (VHE, $E>100$~GeV). WR\,140, the archetype of the class, is a WC7\,+\,O5 binary in a highly eccentric 7.93-year orbit, and its 2024 periastron passage presented an opportunity to search for a second VHE-emitting CWB, the first in the northern sky. We report on an observational campaign carried out between June and December 2024 with the MAGIC telescopes and the Large-Sized Telescope prototype (LST-1) at the Observatorio del Roque de los Muchachos. The data are organised into three independent datasets -- MAGIC-only, LST-1 mono and MAGIC\,+\,LST-1 stereo -- the last being one of the first scientific applications of joint three-telescope observations. No significant VHE emission is found in any of the three configurations over the whole campaign.} 

\section{Introduction}
\label{sec:intro}

Massive stars drive powerful, hypersonic winds. In binary systems the collision of these winds produces an extended wind-collision region (WCR) bounded by two strong shocks, where diffusive shock acceleration can build up populations of relativistic electrons and protons~\cite{eichler1993}. More than 40 colliding-wind binaries (CWBs) have been identified as particle accelerators, almost exclusively through non-thermal synchrotron radio emission from the WCR~\cite{debecker2013}. Both particle populations can give rise to emission at much higher energies: the electrons through inverse Compton scattering off the intense stellar photon fields, and the protons through proton--proton interactions followed by $\pi^0$ decay.

In eccentric systems, the stellar separation, and with it the pre-shock density and the geometry of the WCR, varies considerably along the orbit, so the $\gamma$-ray output is expected to be orbital-phase dependent.

The $\gamma$-ray CWB population nonetheless remains sparse: \etacar{} is the only CWB firmly detected at very high energies (VHE, $E>100$~GeV)~\cite{hess2020,hess2025} and, at high energies (HE, $E>100$~MeV), the only other secure association, apart from \etacar~\cite{martidevesa2021}, is \gvel{}~\cite{martidevesa2020}. We report here on the first VHE campaign covering the periastron passage of a CWB in the northern hemisphere.

This contribution is organised as follows. Section~\ref{sec:wr140} introduces WR\,140 and the orbital configurations of its 2024 periastron passage. Section~\ref{sec:obs} describes the campaign, the three telescope configurations it yields and the corresponding analysis chains. Section~\ref{sec:results} reports the outcome of the signal search, and Section~\ref{sec:concl} summarises the work and its outlook.

\section{WR\,140 and its 2024 periastron passage}
\label{sec:wr140}

WR\,140 (HD\,193793) is the archetypal CWB, a carbon-rich Wolf--Rayet star (WC7pd) with an O-type companion (O5.5fc). Its orbit is the best constrained of any CWB: combining interferometric astrometry with radial velocities, \cite{thomas2021} derive a period $P = 2895.00 \pm 0.29$~d (7.93~yr) and an eccentricity $e = 0.8993 \pm 0.0013$, with stellar masses of $\sim 10\,M_\odot$ (WR) and $\sim 29\,M_\odot$ (O) at a distance of 1.64~kpc. The high eccentricity drives the stellar separation from $\sim 26$~AU at apastron down to $\sim 1.4$~AU at periastron. 

Several features single the system out as a northern VHE target: it is among the most luminous non-thermal radio CWBs known~\cite{abaroa2023}, its WCR is spatially resolved by VLBI~\cite{dougherty2005}, and, together with \etacar{}, it is one of the brightest thermal X-ray emitters of the class~\cite{pollock2005,pollock2021}.

\begin{figure}[t]
  \centering
  \begin{tikzpicture}[scale=0.42]
    \def\ea{4.4}   
    \def\eb{1.925} 
    \def\ec{3.957} 
    \draw[midgray, line width=0.9pt] (-\ec,0) ellipse ({\ea} and {\eb});
    \draw[-{Stealth[length=2mm]}, midgray, line width=0.9pt]
      plot[domain=172:178, samples=6, variable=\t] ({-\ec+\ea*cos(\t)}, {\eb*sin(\t)});
    \filldraw[GammaRed] (0,0) circle (3.2pt);
    \filldraw[GammaTeal] ({-\ec+\ea},0) circle (2.6pt);
    \node[font=\tiny\bfseries, anchor=north west, xshift=0.5mm, yshift=-0.5mm] at ({-\ec+\ea},0) {Periastron};
    \filldraw[GammaTeal] ({-\ec-\ea},0) circle (2pt);
    \node[font=\tiny, anchor=east, xshift=-1.2mm] at (-\ec-\ea,0) {Apastron};
    \filldraw[GammaTeal] ({-\ec+\ea*cos(-61.5)},{\eb*sin(-61.5)}) circle (2.2pt);
    \node[font=\tiny, anchor=north, yshift=-1mm] at ({-\ec+\ea*cos(-61.5)},{\eb*sin(-61.5)}) {1st conj.};
    \filldraw[GammaTeal] ({-\ec+\ea*cos(10.2)},{\eb*sin(10.2)}) circle (2.2pt);
    \node[font=\tiny, anchor=south west, xshift=0.5mm, yshift=0.5mm] at ({-\ec+\ea*cos(10.2)},{\eb*sin(10.2)}) {2nd conj.};
  \end{tikzpicture}
  \caption{Relative orbit of WR\,140, drawn approximately to scale from the elements of~\cite{thomas2021}; the WR star sits at the focus (red). The two stellar conjunctions listed in Table~\ref{tab:ephem} are marked, together with the periastron and apastron positions.}
  \label{fig:orbit}
\end{figure}
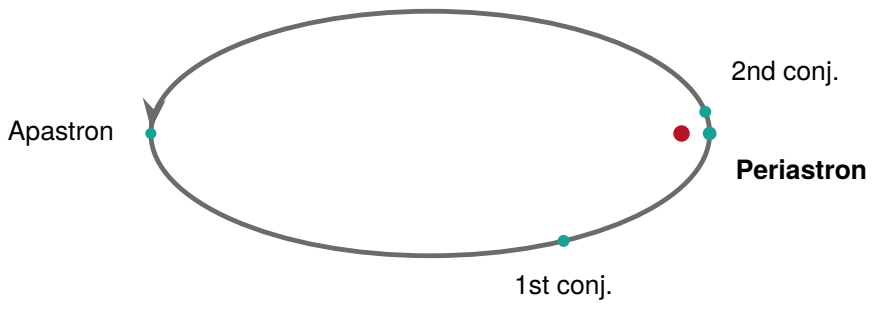

The periastron passage is the natural target for Imaging Atmospheric Cherenkov Telescopes (IACTs). 
There, the order-of-magnitude reduction in stellar separation raises the pre-shock density correspondingly, increasing the number of target protons available for hadronic interactions, while both~\cite{reimer2006} and~\cite{pittard2006} find that the leptonic component is not expected to extend into the TeV range. The orbital solution of~\cite{thomas2021} places the 2024 periastron at MJD\,60636.23 and defines the critical configurations listed in Table~\ref{tab:ephem}; the orbit is sketched in Fig.~\ref{fig:orbit}. Since the next periastron will not occur until 2032, the 2024 passage represented a rare opportunity within the current generation of IACTs.

\begin{table}[t]
    \centering
    \scriptsize
    \setlength{\tabcolsep}{3.5pt}
    \begin{tabular}{lccc}
        \toprule
        \rowcolor{lightgray}
        \textbf{Event} & \textbf{Phase} & \textbf{MJD} & \textbf{Date} \\
        \midrule
        Conj.\ (O in front)  & 0.9555 & 60507.26 & 2024 Jul 16 \\
        Quadrature           & 0.9966 & 60626.31 & 2024 Nov 12 \\
        \textbf{Periastron}  & \textbf{0.0000} & \textbf{60636.23} & \textbf{2024 Nov 22} \\
        Conj.\ (WR in front) & 0.0030 & 60644.92 & 2024 Nov 30 \\
        Quadrature           & 0.0360 & 60740.33 & 2025 Mar 06 \\
        \bottomrule
    \end{tabular}
    \caption{Critical orbital configurations of the 2024--25 periastron passage of WR\,140, derived from the orbital elements of~\cite{thomas2021}.}
    \label{tab:ephem}
\end{table}

\section{Observations and data analysis}
\label{sec:obs}

The campaign was carried out with the IACTs at the Observatorio del Roque de los Muchachos (ORM), La Palma, Spain, at $\sim 2200$~m a.s.l.: the two 17~m MAGIC telescopes, operating stereoscopically since 2009~\cite{aleksic2016}, and the 23~m Large-Sized Telescope prototype (LST-1)~\cite{abe2023lst1}, inaugurated in 2018 and located about 80~m away from the MAGIC site. LST-1 is the first of the Large-Sized Telescopes of the Cherenkov Telescope Array Observatory (CTAO) and is currently operated and scientifically exploited by the CTAO-LST collaboration.

The proximity of the two installations allows the same air shower to be imaged by up to three telescopes simultaneously, so the campaign yields three independent and complementary datasets: \textbf{MAGIC-only}, the two MAGIC telescopes as a stereoscopic pair; \textbf{LST-1 mono}, the LST-1 telescope in monoscopic mode; and \textbf{MAGIC\,+\,LST-1 stereo}, all three telescopes observing simultaneously, with the shower reconstructed from the three images. The last provides the largest effective mirror area and the best angular and energy resolution of the three. This joint three-telescope mode has only recently become available for scientific observations~\cite{abe2023joint}, and the present campaign is one of its first applications to an astrophysical source. Table~\ref{tab:obs} summarises the performance of the three configurations.

\begin{table}[t]
    \centering
    \scriptsize
    \setlength{\tabcolsep}{4pt}
    \begin{tabular}{lcc}
        \toprule
        \rowcolor{lightgray}
        \textbf{Configuration} & \textbf{Mirrors} & \textbf{Sensitivity}$^{\dagger}$ \\
        \midrule
        LST-1 mono             & 23~m                 & 1.1\cu$^{a}$ \\
        MAGIC-only             & 2$\times$17~m        & 0.66\cu$^{b}$ \\
        MAGIC\,+\,LST-1 stereo & 2$\times$17\,+\,23~m & $\sim$0.7\,$\times$\,MAGIC$^{c}$ \\
        \bottomrule
    \end{tabular}
    \caption{The three telescope configurations used in the campaign. $^{\dagger}$Published 50~h integral sensitivities for point-like sources with a Crab-like spectrum, in per cent of the Crab Nebula flux: $^{a}$above 250~GeV~\cite{abe2023lst1}; $^{b}$above 220~GeV~\cite{aleksic2016}. $^{c}$No integral sensitivity has been published for the three-telescope mode; the joint analysis detects fluxes $\sim 30\%$ weaker than MAGIC-only, averaged over the differential sensitivity between 200~GeV and 3~TeV~\cite{abe2023joint}.}
    \label{tab:obs}
\end{table}

Observations were scheduled between June and December 2024, with a cadence that increased as periastron approached, and covered the orbit from before the first conjunction, through periastron, to shortly after the second conjunction. The coverage was subject to two limitations: the November 2024 quadrature could not be observed owing to high Moon illumination, and the visibility of WR\,140 from the ORM degraded towards the end of the year. Therefore, the observations closest to periastron were taken at increasingly large zenith angles and under progressively worse atmospheric conditions until the source became unobservable shortly after the second conjunction.

The MAGIC-only dataset was processed with the standard MAGIC Analysis and Reconstruction Software (\textsc{mars})~\cite{zanin2013}. The LST-1 mono dataset was processed with \textsc{lstchain}~\cite{lstchain} and the MAGIC\,+\,LST-1 stereo dataset with \textsc{magic-cta-pipe}~\cite{magicctapipe}, the dedicated pipeline that combines the data products of both software installations for joint three-telescope reconstruction. These last two datasets were subsequently analysed with \textsc{gammapy}~\cite{gammapy2023}. Data quality selection was based on the stability of the cosmic-ray background rate and on the atmospheric transmission measured by the on-site LIDAR, with criteria specific to each configuration.

\section{Results}
\label{sec:results}

Each of the three datasets was searched independently for a point-like excess at the position of WR\,140. No significant $\gamma$-ray excess is found in any of the three telescope configurations over the campaign as a whole. Since the three analyses rest on different telescopes, different reconstruction chains and different software, their agreement provides an internal consistency check on the null result rather than a repetition of a single measurement.

The significances, flux upper limits and spectral constraints derived from the campaign, together with an orbital-phase-resolved analysis of the individual observing periods, are being finalised and will be reported in a forthcoming publication~\cite{frias27}.

\section{Conclusions}
\label{sec:concl}

The proximity of WR\,140 (1.64~kpc) and the high kinetic power of its stellar winds make it one of the most promising CWB candidates for a VHE detection in the northern sky, and its 2024 periastron passage was probably the last opportunity to observe this configuration with the current generation of IACTs. The campaign covered both stellar conjunctions and periastron in three independent telescope configurations, including one of the first scientific uses of joint MAGIC\,+\,LST-1 observations.

No significant VHE emission is found in any of the three configurations over the campaign as a whole. The resulting upper limits -- the first at VHE for this system -- together with the orbital-phase-resolved analysis will be reported in a forthcoming publication. Looking further ahead, the CTAO-North array, with its improved sensitivity, will be the instrument to revisit WR\,140 and the wider CWB population~\cite{cta2019}.


\section*{Acknowledgements}

Regarding the MAGIC collaboration we would like to thank the Instituto de Astrof\'{\i}sica de Canarias for the excellent working conditions at the Observatorio del Roque de los Muchachos in La Palma. The financial support of the German BMFTR, MPG and HGF; the Italian INFN and INAF; the Swiss National Fund SNF; the grants PID2022-136828NB-C41, PID2022-137810NB-C22, PID2022-138172NB-C41, PID2022-138172NB-C42, PID2022-138172NB-C43, PID2022-139117NB-C41, PID2022-139117NB-C42, PID2022-139117NB-C43, PID2022-139117NB-C44, CNS2023-144504 funded by the Spanish MCIN/AEI/ 10.13039/501100011033 and "ERDF A way of making Europe"; the Indian Department of Atomic Energy; the Japanese ICRR, the University of Tokyo, JSPS, and MEXT; the Bulgarian Ministry of Education and Science, National RI Roadmap Project D01-135/16.07.2025 and the Academy of Finland grant nr. 320045 is gratefully acknowledged. This work has also been supported by Centros de Excelencia ``Severo Ochoa'' y Unidades ``Mar\'{\i}a de Maeztu'' program of the Spanish MCIN/AEI/ 10.13039/501100011033 (CEX2019-000918-M, CEX2021-001131-S, CEX2024-001441-S, CEX2025-001609-S), by AST22\_00001\_9 with funding from NextGenerationEU funds and by the CERCA institution and grants 2021SGR00426, 2021SGR00607 and 2021SGR00773 of the Generalitat de Catalunya; by the Croatian Science Foundation (HrZZ) Project IP-2022-10-4595 and by the University of Rijeka Project uniri-mzi-25-3 funded by the European Union - NextGenerationEU; by the Deutsche Forschungsgemeinschaft (SFB1491) and by the Lamarr-Institute for Machine Learning and Artificial Intelligence; by the Polish Ministry of Science and Higher Education grant No. 2025/WK/04; by the European Union (ERC/MicroStars, 101076533 and INFRA/ACME, 101131928); by the Brazilian MCTIC, the CNPq Productivity Grant 309053/2022-6 and FAPERJ Grants E-26/200.532/2023 and E-26/211.342/2021; and by the Higher Education and Science Committee of the Republic of Armenia (research project No. 23LCG-1C004).

The CTAO-LST collaboration gratefully acknowledges financial support from the agencies and organizations listed here: \url{https://lst.iac.es/collaboration/acknowledgments.}

 GMD acknowledges support from the Beatriu de Pin\'os postdoctoral grant programme of the Departament de Recerca i Universitats de la Generalitat de Catalunya (2024 BP 00244). This work has been supported by the grant PID2024-155316NB-I00 funded by MICIU /AEI /10.13039/501100011033 / FEDER, UE and CSIC PIE 202350E189. This work was also supported by the Spanish program Unidad de Excelencia María de Maeztu financed by MCIN/AEI/10.13039/501100011033, and by the MaX-CSIC Excellence Award MaX4-SOMMA-ICE.

\printbibliography[title={References}]

\clearpage
\onecolumn

\section*{Full Author List: MAGIC Collaboration and CTAO-LST Project}
\scriptsize
\noindent
\vskip0.5cm
K.~Abe$^{1}$,
S.~Abe$^{2}$,
J.~Abhir$^{3}$,
A.~Abhishek$^{4}$,
V.~A.~Acciari$^{5}$,
F.~Acero$^{6,7}$,
A.~Aguasca-Cabot$^{5}$,
I.~Agudo$^{8}$,
I. Albanese$^{9,10}$,
D.~Ambrosino$^{11}$
% ...

\vskip1cm 

$^{1}$Department of Physics, Tokai University, 4-1-1, Kita-Kaname, Hiratsuka, Kanagawa 259-1292, Japan,
$^{2}$Institute for Cosmic Ray Research, University of Tokyo, 5-1-5, Kashiwa-no-ha, Kashiwa, Chiba 277-8582, Japan,
$^{3}$ETH Zürich, CH-8093 Zürich, Switzerland,
$^{4}$INFN and Universitá degli Studi di Siena, Dipartimento di Scienze Fisiche, della Terra e dell'Ambiente (DSFTA), Sezione di Fisica, Via Roma 56, 53100 Siena, Italy,
$^{5}$Institut de Fisica d'Altes Energies (IFAE), The Barcelona Institute of Science and Technology, Campus UAB, 08193 Bellaterra (Barcelona), Spain,
$^{6}$Universit\'e Paris-Saclay, Universit\'e Paris Cit\'e, CEA, CNRS, AIM, F-91191 Gif-sur-Yvette Cedex, France,
$^{7}$FSLAC IRL 2009, CNRS/IAC, La Laguna, Tenerife, Spain,
$^{8}$Instituto de Astrofísica de Andalucía-CSIC, Glorieta de la Astronomía s/n, 18008, Granada, Spain,
$^{9}$Centro di Ateneo di Studi e Attività Spaziali “Giuseppe Colombo”, Via Venezia 1, I-35131 Padova - Italy,
$^{10}$INFN Sezione di Padova and Universit\`a degli Studi di Padova, Via Marzolo 8, 35131 Padova, Italy,
$^{11}$INFN Sezione di Napoli, Via Cintia, ed. G, 80126 Napoli, Italy,
% ...

\end{document}